\documentclass[a4paper,11pt]{article}
\pdfoutput=1

\usepackage{jcappub}

\usepackage[T1]{fontenc}
\usepackage{amsmath}
\usepackage{amssymb}
\usepackage{aas_macros}
\usepackage{graphicx}
\usepackage{xspace}

\providecommand{\farcs}{\mbox{\ensuremath{.\!\!^{\prime\prime}}}}
\providecommand{\farcm}{\mbox{\ensuremath{.\mkern-4mu^\prime}}}

\title{Redshift slices without object catalogs: a learned transformation of the SPHEREx spectral cube}

\author[a]{A. Slosar}

\affiliation[a]{Physics Department\\Brookhaven National Laboratory\\Upton NY 11973 USA}

\emailAdd{anze@bnl.gov}

\abstract{
When generating redshift slices from photometric cosmological data one usually starts with a catalog of objects detected in the source images. A subset of these objects is selected with the aim of achieving a level of localization in redshift. In this paper we investigate a different approach where catalog generation is skipped altogether; instead source images are used to directly generate target redshift maps. This approach has the clear advantage that it avoids the problem of blending, which dominates for either low resolution or very deep data. The recently released SPHEREx DR1 offers an obvious trial case: its spectral cube has relatively low angular resolution ($6\farcs15$ detector pixels, resampled to $12\farcs9$ on the sky), but many spectral channels (102). We use a trainable non-linear but local transformation on the full-resolution spectral cube data that generates a HEALPix ${\rm Nside}=2048$ map. The transformation is optimized using a loss function that requires maximum correlation with a target sample of DESI spectroscopic galaxies and quasars on large scales in the area of overlap. Such a transformation can then be applied to the full SPHEREx survey area to achieve nearly full extragalactic sky redshift slice maps. We achieve reasonable redshift localization at redshifts below $z=1$. Beyond $z=1$ the maps still respond to structure out to $z\sim 3$, but with a rather poor redshift resolution. Because the transformation is local, the bias must be linear on large scales. The cross-correlation with the Planck and ACT lensing maps is detected at 
an aggregate significance of $110\sigma$ over the $\ell\leq 1535$ range ($79\sigma$ over linear scales $k_{\rm max}<0.15h$/Mpc). We make proof-of-principle measurements of $\sigma_8$ and $\Omega_m$ with percent-level statistical accuracy. 
}

\begin{document}
\maketitle
\flushbottom

\section{Introduction}
\label{sec:intro}

Photometric surveys reach cosmology through redshift slices: maps of the projected density of some tracer whose distribution along the line of sight is known. The usual route starts from images, builds a catalog of objects, and then either assigns a photometric redshift to every object or selects a population (by magnitude, color and size) whose redshift distribution is calibrated as a whole, increasingly by its angular cross-correlation with a spectroscopic sample~\cite{0805.1409,1303.4722}. The catalog is the weak point when the data are deep or of low angular resolution. Objects blend, the detection and the photometry of one object depend on its neighbors, and the selection function of the catalog becomes a function of everything else on the sky.

Intensity mapping avoids the catalog: all light is kept and the statistics are those of maps~\cite{1709.09066}. Without a narrow line to tag redshift, the line-of-sight origin of the light has to be found by other means. Broadband intensity tomography does this by cross-correlating an intensity map with spectroscopic reference samples in redshift slices, which gives the redshift distribution of the emission that the map contains~\cite{1810.00885}; the same idea can be applied to broad spectral features~\cite{2506.13863}. These methods take the map as given and measure what is in it.

Here we turn the question around. Given a cube of low-resolution spectra, we ask for the function of the data in each small patch of sky whose output, as a map, follows the large-scale structure in a chosen redshift window as closely as possible. The function is a small neural network and it is trained on the clustering itself: the loss is the correlation, in harmonic space, between the output map and the map of a spectroscopic sample weighted by the window. This is the cross-correlation of clustering redshifts used as a training objective. The network sees only fine pixels that are inside one output pixel, so it cannot learn the sky; whatever it learns is a local property of the spectra and can be applied to any area with SPHEREx coverage.

SPHEREx~\cite{1412.4872,2511.02985} is a natural test. It observes the whole sky in 102 spectral channels between 0.75 and 5~$\mu$m with $6\farcs15$ pixels, which places it between imaging surveys with a handful of bands and spectroscopic surveys. Its cosmology program is built on a catalog: forced photometry at the positions of sources known from deeper external imaging, followed by spectrophotometric redshifts~\cite{2312.04636}, with confusion and blending as limiting factors~\cite{2510.01410}. The spectral cubes~\cite{2603.25790} contain more than the cataloged sources, and we use them directly. The spectroscopic sample is the first data release of DESI~\cite{1611.00036,2503.14745}, which overlaps SPHEREx on about 11,000~deg$^2$.

The paper is organized as follows. Section~\ref{sec:data} describes the data, section~\ref{sec:method} the transformation, its training and the measurements made on the maps. Section~\ref{sec:results} presents the maps and their kernels, section~\ref{sec:lensing} the cross-correlation with CMB lensing and the fits of $\sigma_8$ and $\Omega_m$, and section~\ref{sec:neff} the effective number density of the maps. We conclude in section~\ref{sec:conclusions}.

Throughout this paper, the following model is taken as fiducial: flat $\Lambda$CDM with $h=0.675$, $\omega_b=0.022$, $\omega_c=0.12$, $n_s=0.965$ and $A_s=2.1\times10^{-9}$, for which $\Omega_m=0.313$ and $\sigma_8=0.814$.

\section{Data}
\label{sec:data}

\subsection{SPHEREx}
\label{sec:SPHEREx}

We use the Spectral All-Sky Cube of the first SPHEREx data release~\cite{2511.15823,2603.25790}\footnote{\url{https://doi.org/10.26131/IRSA679}} in its HEALPix~\cite{astro-ph/0409513} form. The cube has pixels of $N_{\rm side}=16384$ ($12\farcs9$) and 102 channels. It is distributed in 12,288 tiles of $512\times512$ pixels, each tile being one pixel of $N_{\rm side}=32$. For every pixel and channel the cube gives the surface brightness, the number of exposures that contributed, and a set of flags.

Five channels are not used: channels 14 to 16, which hold the He\,{\sc i} airglow line at 1.083~$\mu$m, and channels 50 and 51, which are empty in this release. A pixel-channel without exposures is marked invalid. For the maps analyzed here we subtract, in each channel, the median surface brightness in aligned cells of $64\times64$ pixels ($13\farcm7$).  A cell with fewer than 400 usable pixels in a channel is masked in that channel. Adding a constant brightness to a cell shifts its median by the same amount and leaves its residuals unchanged. This suppresses smooth zodiacal emission at the cost of suppressing smooth extragalactic emission as well. Structure within a cell survives, including compact sources whose abundance fluctuates on much larger angular scales. The resulting density maps can therefore trace large-scale clustering, while the cell-averaged diffuse intensity is lost. Without the median subtraction, the results are largely similar, but the neural network performance is measurably worse.

We express the residual brightness in fixed units for each wavelength channel. In each of 64 survey tiles we measure $1.4826$ times the median absolute residual in the channel, and take the median of those 64 measurements as its scale. Every pixel in the survey uses the same scale for that channel. This brings channels of different scatter into a comparable numerical range and preserves relative brightness across the sky at a given wavelength. Source fluctuations contribute to the scale along with instrumental noise. The median limits the influence of rare bright pixels. The network receives four numbers per pixel and channel: the scaled residual $x$ compressed as $\operatorname{asinh}(x/3)$, the square root of the number of exposures in units of 9, a validity bit, and the logarithm of the wavelength.

The flags need care. The SOURCE flag of the SPHEREx pipeline marks pixels near objects of a reference catalog compiled from external surveys, among them the DESI Legacy Imaging Surveys~\cite{1804.08657}, from which the DESI targets are selected; the OUTLIER flag is computed only where SOURCE is not set and so carries the same information as holes in its pattern~\cite{2505.24856,2511.15823}. A network that is given either flag is given a photometric catalog. In an early test the network with the OUTLIER flag as an input reached a higher correlation with the target than without it, and the flag alone, with the spectra set to zero, reached more than half of that. Neither flag is used here, not as an input and not in the background or noise estimates. The Gaia stellar density~\cite{2208.00211} and the dust map of~\cite{astro-ph/9710327} are used to select the sky for the power spectra and as templates (section~\ref{sec:spectra}), never as inputs.

\subsection{DESI DR1}
\label{sec:desi}

The spectroscopic sample consists of the large-scale-structure catalogs of DESI DR1~\cite{2503.14745,2405.16593,2411.12020} for four tracers: the bright galaxy sample (BGS, $z<0.5$), luminous red galaxies (LRG, $0.4<z<1.1$), emission-line galaxies (ELG, $0.8<z<1.6$) and quasars (QSO, $0.8<z<3.5$), with their weights and random catalogs.

To combine tracers, and to turn a correlation with galaxies into a relative response to matter, we need the bias of each tracer as a function of redshift. We measure it from the angular auto-spectra of each tracer in Gaussian redshift windows of width 0.03 (BGS, LRG), 0.04 (ELG) and 0.06 (QSO), spaced by two widths. The model for a window is $b^2 A_\ell + b B_\ell + C_\ell + s N$, where $A_\ell$ is the spectrum of matter seen through the window, $B_\ell$ and $C_\ell$ are the redshift-space distortion terms, all from CAMB~\cite{astro-ph/9911177} without the Limber approximation and with its default non-linear matter power~\cite{2009.01858}, and $sN$ is a free multiple of the Poisson shot noise that absorbs its departures from Poisson. Fits with $k<0.4$ and $k<0.15\,h\,{\rm Mpc}^{-1}$ agree to about one percent. A quadratic in redshift per tracer is then used as $b_T(z)$. Above $z=2.04$ the quasar bias follows the redshift dependence of~\cite{1705.04718}, with which a direct measurement to $z=3.1$ agrees to 6\% or better. All biases refer to the fiducial cosmology.

The same catalogs, cut into Gaussian slices of width 0.05 on a grid of 0.1 in redshift, are the reference with which the redshift kernel of any map is measured (section~\ref{sec:nz}). For this purpose we use BGS up to $z=0.4$, LRG from 0.5 to 0.8 and quasars from 0.9. ELGs are left out of the reference: their cross-spectra with LRGs and with our maps fall below the linear expectation.

\paragraph{Targets.} A training target is a map of the matter overdensity seen through a Gaussian window $W(z)$ centered on $z_0$. We use thirteen windows: ten narrow ones at $z_0=0.1,0.2,\ldots,1.0$ with width $\sigma_z=0.06\,(1+z_0)$, and three broad ones at $z_0=1.5$, 2.0 and 2.5 with $\sigma_z=0.375$. Narrower windows above $z=1$ were tried first; the resulting maps were strongly correlated with each other, which led to the broad windows. For each window all tracers are combined. A galaxy of tracer $T$ at redshift $z$ enters with weight
\begin{equation}
u = \frac{W(z)\,b_T(z)}{\sum_{T'} b_{T'}^2(z)\,\bar n_{T'}(z)}\,,
\end{equation}
where $\bar n_T(z)$ is the mean density of the tracer per unit redshift and the sum runs over the tracers that cover the pixel. With these weights the sum over galaxies, minus the same sum over the randoms, responds to the matter overdensity as $W(z)$ with unit bias whatever the mix of tracers, and has the least shot noise. The target $t$ is this difference in units of its mean response, on pixels of $N_{\rm side}=2048$ ($1\farcm7$).

\paragraph{Areas.} The union of the tracer footprints that has SPHEREx data is 11,342~deg$^2$. It is divided into cells of $N_{\rm side}=8$ (54~deg$^2$), which are assigned at random to three areas: training (226 cells, 71\% of the pixels), validation (35 cells, 10\%) and held-out (63 cells, 19\%). The training area is used to fit the networks, the validation area to choose the training step that is kept, and the held-out area for tests of generalization. The held-out area was first looked at after all networks were frozen.

\subsection{CMB lensing}
\label{sec:cmblensing}

We use the lensing convergence maps of ACT DR6~\cite{2304.05202,2304.05203} and of Planck PR4~\cite{2206.07773}, with their masks and with the simulated reconstructions that come with each release. The simulations are used in pairs, reconstructed and input convergence, to measure the transfer function of each reconstruction on the masks of our analysis, known as the Monte Carlo normalization correction~\cite{2309.05659}; it is between 1.00 and 1.01 for ACT and between 0.97 and 0.99 for Planck. The two reconstructions share CMB modes where they overlap. We therefore use three combinations: ACT on its mask, Planck on its mask, and ACT together with Planck outside the ACT mask, which are two independent areas and our default.

\subsection{Area overlaps}

\begin{figure}[t]
\centering
\includegraphics[width=\linewidth]{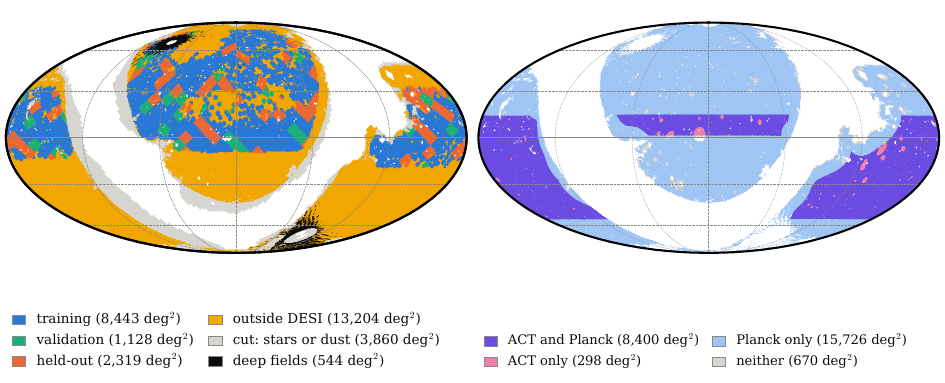}
\caption{Left: the sky on which the maps are made, in equatorial coordinates with ${\rm RA}=180^\circ$ at the center. Inside the DESI footprint the colors show the training, validation and held-out areas; outside it the maps are applied without any spectroscopy. Gray marks the sky that is cut for the power spectra because the stellar density or the reddening is above the range of the training set, black the SPHEREx deep fields. Right: the coverage of the sky used by the ACT DR6 and Planck PR4 lensing masks.}
\label{fig:areas}
\end{figure}

Figure~\ref{fig:areas} shows the sky involved. The maps are made on all SPHEREx tiles inside the ACT or the Planck lensing mask. For the power spectra this sky is cut to the stellar density and dust reddening found in the training set, and the two SPHEREx deep fields at the ecliptic poles are left out (section~\ref{sec:spectra}).

\section{Method}
\label{sec:method}

\begin{figure}[t]
\centering
\includegraphics[width=\linewidth]{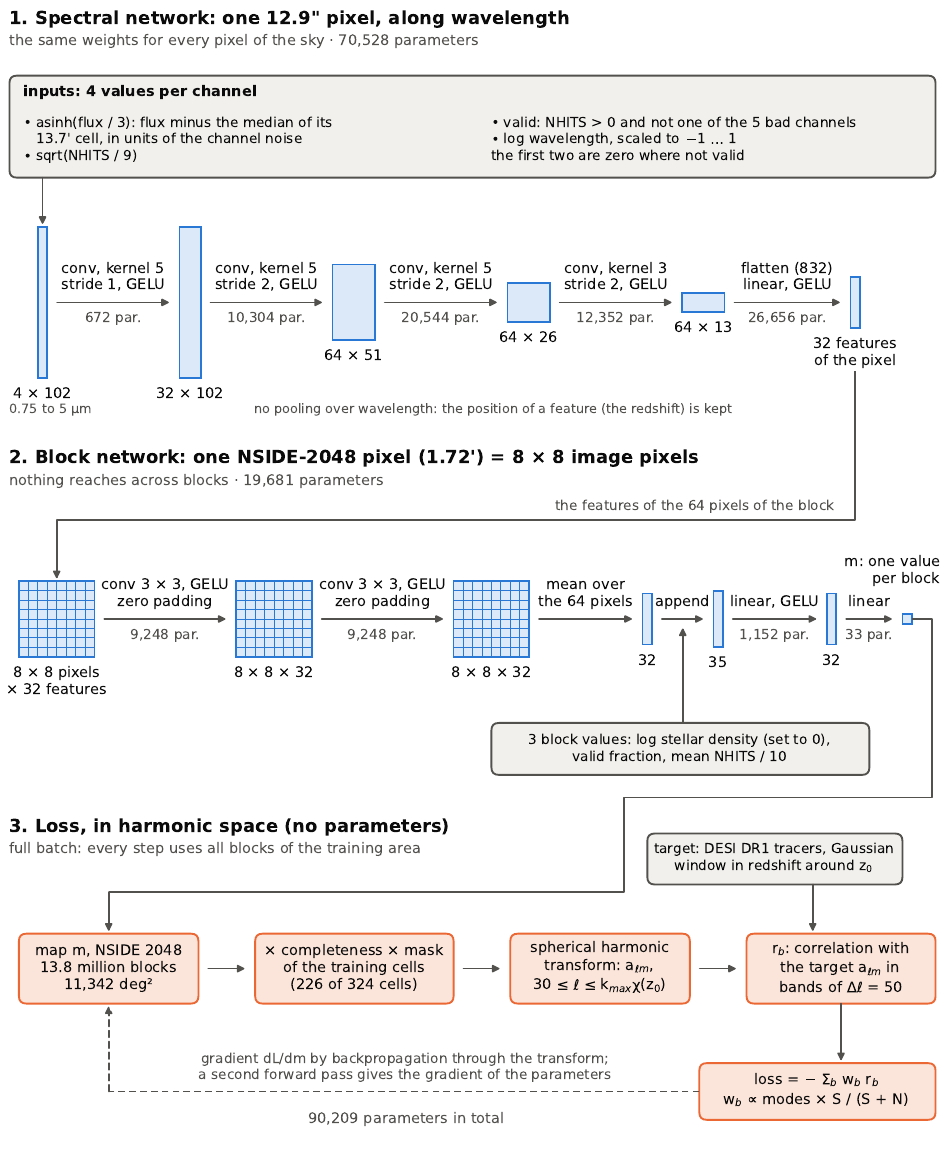}
\caption{The transformation and its training. Panel 1: the spectral network, applied to every SPHEREx pixel. Panel 2: the block network, which combines the $8\times8$ pixels of one output pixel. Panel 3: the loss, computed in harmonic space on the whole training area at every step.}
\label{fig:network}
\end{figure}

\subsection{Transformation}
\label{sec:transformation}

The transformation takes the $8\times8$ cube pixels that make up one pixel of $N_{\rm side}=2048$, with their 102 channels, and returns one number (figure~\ref{fig:network}). It has two parts. The spectral network acts on one cube pixel at a time. Four one-dimensional convolutions along wavelength, with kernels of 5, 5, 5 and 3 channels and strides of 1, 2, 2 and 2, take the four inputs per channel to 64 features on 13 wavelength positions; these are flattened, not pooled, so that the position of a feature along wavelength, which is where the redshift information is, survives, and a linear layer reduces them to 32 features of the pixel. The block network then applies two $3\times3$ convolutions to the $8\times8$ grid of pixel features, averages over the 64 pixels, appends the fraction of valid data and the mean number of exposures of the block, and ends in two linear layers. The non-linearity is GELU~\cite{1606.08415} throughout. There are 90,209 parameters, 70,528 of them in the spectral network.

Nothing reaches across output pixels. The map is therefore a strictly local function of the cube, the same everywhere, and it can be evaluated on any part of the sky. It also means that the network has no access to position and cannot learn the large-scale pattern of the target directly.

We compared variants on single targets before fixing this form: a smaller spectral network, a block network without the $3\times3$ context, different compressions of the flux, more features, and a higher maximum multipole in the loss. The differences in the validation score were at or below the scatter between random initializations, about 0.01, so the choice is not critical. Two comparisons are informative. For the LRG target at $z_0=0.5$ of our first tests, a linear combination of the channels, the same for every pixel, reaches a correlation of 0.29 on the validation area where the network reaches 0.71: most of the information is in non-linear functions of the spectrum. And with the flux input set to zero the network reaches 0.02: it is the spectra that carry the signal, not the exposure pattern.

\subsection{Loss function}
\label{sec:loss}

Let $m$ be the output map and $t$ the target. Both are multiplied by the completeness of the target and by the mask of the area in use, the mean is removed, and both are transformed to spherical harmonic coefficients $a_{\ell m}$ and $t_{\ell m}$. In bands $b$ of width $\Delta\ell=50$ starting at $\ell=30$ we form the correlation coefficient
\begin{equation}
r_b=\frac{\sum_{\ell m\in b}{\rm Re}\,(a_{\ell m}t^*_{\ell m})}{\left[\sum_{\ell m\in b}|a_{\ell m}|^2\sum_{\ell m\in b}|t_{\ell m}|^2\right]^{1/2}}
\end{equation}
and the loss is $-\sum_b w_b r_b$, with weights $w_b$ proportional to the number of modes in the band times the fraction of the target power that is not shot noise. The bands extend to $\ell_{\rm max}=k_{\rm max}\,\chi(z_0)$ with $k_{\rm max}=0.4\,h\,{\rm Mpc}^{-1}$, from $\ell_{\rm max}=117$ at $z_0=0.1$ to 1614 at $z_0=2.5$. This is well beyond the linear regime. We use it because the number of modes is what constrains the network, and because a correlation coefficient does not require a model of the spectra; the kernels are later measured on $k<0.25\,h\,{\rm Mpc}^{-1}$ and the cosmological fits are restricted to $k<0.15\,h\,{\rm Mpc}^{-1}$. The normalization of the map is not constrained by the loss.

The loss is global, but the map is linear in the outputs of the network for the individual pixels, so the exact gradient can be computed in two passes: one forward pass for the whole map, one transform with its gradient with respect to the map, obtained by back-propagation through the transform, and a second pass that turns that gradient into the gradient of the parameters. Every step uses all pixels of the training area. The spherical harmonic transforms run on GPUs and are differentiable\footnote{\url{https://github.com/slosar/almond}}.

\paragraph{Off-window penalty.} A map that correlates well with its target may still respond to matter at other redshifts, because the spectra of galaxies at different redshifts are not orthogonal. To suppress this we add a penalty. For every other window $o$ that is far enough from the window of the map, the target $t_o$ is split into its regression on $t$ and the remainder $t_o^\perp$, and the correlation coefficient $q_{o,b}$ of the map with $t_o^\perp$ is computed band by band. The quantity $q_{o,b}$, which we call the leak, vanishes for a map proportional to its own target. The loss becomes
\begin{equation}
L=-\sum_b w_b\,r_b+\lambda\sum_o\sum_b w_b\,q_{o,b}^2\,.
\end{equation}
Far enough means at least 0.2 in redshift for the narrow windows and 0.75 for the broad ones. From tests at $z_0=0.5$ we chose $\lambda=3$: smaller values leave the response outside the window in place and larger ones only lower the score.

\paragraph{Training.} We use AdamW~\cite{1711.05101} with a learning rate of $2\times10^{-3}$, ten steps of warm-up and a cosine decay, and a weight decay of $10^{-4}$. The validation score, minus the penalty where there is one, is computed at every step and the parameters of the best step are kept. Each window is trained in two stages. The first stage has no penalty and 300 steps (600 for the broad windows). The second continues from its result twice, once without and once with the penalty, for 120 steps (200) at half the learning rate. Both maps of a window have therefore seen the same amount of training, and the penalized network starts from a good solution, which matters: from a random start with the penalty the training does not converge at high redshift. For the narrow windows, further training from these networks changes none of the results below.

\paragraph{Null test.} The pipeline was run with the SPHEREx data of every tile replaced by the data of another tile of similar coverage, while target and masks stayed in place. The correlation with the target on the held-out area is then $-0.006\pm0.019$: masks, mean subtraction and transforms produce no correlation of their own. In the same run the training score rises to 0.46 within 300 steps while the validation score stays at zero. The network can memorize the training area, and the validation area is what protects against it. This becomes relevant above $z=1$ (section~\ref{sec:results}).

\subsection{Fitting n(z) and magnification bias}
\label{sec:nz}

What we call the redshift kernel of a map is its response to matter per unit redshift: if $\delta(\hat n,z)$ is the matter overdensity, the part of the map that follows matter is $m(\hat n)=\int dz\,R(z)\,\delta(\hat n,z)$. For a map of galaxy counts $R$ would be the bias times the redshift distribution. $R(z)$ is in the units of the map, and we write $R(z)=b\,r(z)$ with $\int r\,dz=1$.

We measure the cross-spectrum of each map with each DESI reference slice in multipole bands. A galaxy in a reference slice can supply light to the map and a count to DESI. This gives a white cross-power in addition to the scale-dependent clustering. With $p_j(z)$ the normalized selection of slice $j$ and $b_j$ its measured bias, the model is
\begin{equation}
 C^{mj}_\ell =
 \int dz\, R(z)\big[b_j\,p_j(z)+M_j(z)\big]\,
 \frac{H(z)}{c\,\chi^2(z)}P\!\left(\frac{\ell+1/2}{\chi(z)},z\right)
 + \int dz\,p_j(z)\,N(z) .
 \label{eq:dj}
\end{equation}
Here $P$ is the non-linear matter power of the fiducial cosmology. The first term in the bracket is clustering with a linear bias. The second is the magnification of the counts of slice $j$ by the matter in front of it, to which the map responds: $M_j$ is the convergence kernel of the sources of the slice, each weighted with the coefficient $5s-2$ of its tracer, where $s$ is the slope of the number counts (equation~\ref{eq:mag}). The last term is the white cross-power, written as the average over the slice of a function $N(z)$ of redshift.

Both functions are sums of the same $K$ Gaussians,
\begin{equation}
R(z)=\sum_{k=1}^{K}a_k\,e^{-(z-\mu_k)^2/2\sigma_k^2}\,,\qquad
N(z)=\sum_{k=1}^{K}n_k\,e^{-(z-\mu_k)^2/2\sigma_k^2}\,.
\label{eq:gauss}
\end{equation}
A component has one center and one width, shared by the response and the white cross-power, which come from the same sources, and two amplitudes, each of either sign. All slices of the three tracers are fitted together, on the whole DESI overlap: 29 slices and 1,292 band powers for a narrow map, 33 slices and 1,508 band powers for a broad one. We convolve equation~(\ref{eq:dj}) with the measured band windows and use the bands of slice $j$ contained in $30\leq\ell\leq0.25\,h\,{\rm Mpc}^{-1}\chi(z_j)$. The multipole dependence separates clustering from white power, and the range beyond the linear scales is there for this lever arm: with $k<0.15\,h\,{\rm Mpc}^{-1}$ the slice at $z_j=0.1$ has three bands and the two terms can hardly be told apart at any redshift. Our band powers end at $\ell=800$, so that the slices beyond $z=1.65$ stop short of this limit, at $k=0.18\,h\,{\rm Mpc}^{-1}$ for the last one.

The covariance is the Gaussian covariance of the band powers of all slices, including the blocks between slices: all cross-spectra of a map share the modes of that map, and neighboring slices share galaxies. We find that the Gaussian covariance made from the measured spectra produces biased fits, since upward noise fluctuations get downweighted in the fit---the effect is surprisingly large at about 20\% in the amplitude of the response. Therefore, we evaluate it with smooth model spectra and not with the measured ones (appendix~\ref{app:kernel}). 

The number of components is chosen map by map. We start with one Gaussian and add components as long as the response amplitude of the added one differs from zero by at least 1.8 of its jackknife errors, which come from refits with each of 32 regions of the sky left out. The threshold corresponds to approximately two standard deviations or more, because the delete-one jackknife overestimates the errors of band powers (appendix~\ref{app:kernel}). A component is also added, whatever its amplitude, if $\chi^2$ of the fit without it exceeds its degrees of freedom by more than three times $\sqrt{2\,{\rm dof}}$: two nearly cancelling Gaussians can remove a large misfit while neither amplitude is determined on its own. The number of components retained for each map and the quality of the fits are given with the results (section~\ref{sec:results}, table~\ref{tab:fits}). The lensing and map auto-spectra use only the shape $r(z)=R(z)/\int R(z')\,dz'$, and the jackknife refits give its uncertainty.

\paragraph{Magnification.} For a slice that lies behind the kernel of a map, magnification is the only term of equation~(\ref{eq:dj}) that responds to matter, and every quasar slice is in this position for the low-redshift maps. Leaving the term out raises $\chi^2$ by up to 112 per map. The same holds, with a smaller effect, for the LRG and BGS slices behind the lowest windows, and we include the term for all three tracers. Its coefficient cannot be calibrated on our data independently of the amplitude of the response, which is tied to the DESI biases, and we take $s$ from the literature: for the quasars from the response of the DESI target selection to a shift of the photometry~\cite{2512.17865}, and for BGS and LRG from the lens magnification coefficients of~\cite{2506.21677}. Magnification of sources in the SPHEREx map contributes to the response $R$ itself~\cite{2510.23565}. If the published coefficients are rescaled by one free factor per tracer, the data prefer $1.28\pm0.05$ for the quasars and $0.75\pm0.11$ for the LRGs; the shape of the kernels does not depend on these factors within its errors.

\subsection{Power spectra and covariance}
\label{sec:spectra}

Auto- and cross-spectra are measured on the maps of $N_{\rm side}=2048$ averaged to $N_{\rm side}=1024$, with the pseudo-$C_\ell$ estimator of NaMaster~\cite{1809.09603} in 33 bands between $\ell=30$ and 1535. The mask of a map is the fraction of valid pixels; for the cross-spectra with lensing it is multiplied by the lensing mask.

Outside the DESI footprint the sky is cut to the conditions of the training set: stellar density and reddening below the 99.9th percentiles found there. The two SPHEREx deep fields at the ecliptic poles are removed from the spectra, although they stay in the training. There the number of exposures is several times that of the rest of the sky and the mean of the maps departs from it, by more than the linear projection of the exposure template removes. We leave out the pixels with a mean of 18 or more exposures; this is 2\% of the sky and changes $\sigma_8$ by less than 0.005. The sky that remains is 25,085~deg$^2$, of which 11,146~deg$^2$ are inside the DESI footprint and 8,691~deg$^2$ inside the ACT mask.

Six templates are projected out of every map at the level of the estimator~\cite{1809.09603}: the number of exposures, the rms of the noise-scaled spectra, the fraction of valid data, the stellar density, the dust reddening, and the inverse sine of the ecliptic latitude as a proxy for the zodiacal light. The bias that the projection introduces is corrected for the auto-spectra and the lensing cross-spectra. The lensing cross-spectra are divided by the transfer function of section~\ref{sec:cmblensing}. Covariances are Gaussian, computed with the measured spectra, and include the blocks between different windows: auto with auto, lensing cross with lensing cross, and lensing cross with auto.

\subsection{Fitting $\sigma_8$ and $\Omega_m$}
\label{sec:s8method}

For a map with kernel $b\,r(z)$ the Limber approximation gives
\begin{equation}
C^{\kappa m}_\ell=b\int dz\,r(z)\,W_\kappa(z)\,w_\ell(z)\,,\qquad
C^{mm}_\ell=b^2\int dz\,r^2(z)\,w_\ell(z)+N\,,
\label{eq:model}
\end{equation}
with $w_\ell(z)=P\!\left((\ell+\tfrac12)/\chi,z\right)H/(c\,\chi^2)$, $P$ the non-linear matter power, $W_\kappa$ the CMB lensing kernel and $N$ a white term. The combination $(C^{\kappa m})^2/(C^{mm}-N)$ does not depend on $b$ and measures the amplitude of matter fluctuations, as for galaxies~\cite{1909.07412,2111.09898,2407.04607}. We fit the bands with $\ell\leq k_{\rm max}\chi(z_0)$, $k_{\rm max}=0.15\,h\,{\rm Mpc}^{-1}$. These few bands do not determine $N$; we let it vary between zero and the level of the auto-spectrum at $\ell>900$, where it is flat.

Two fits are made. In the first, each window is fitted alone at the fiducial cosmology with a free amplitude of the matter power, which gives $\sigma_8$ per window. In the second, one $\sigma_8$ and one $\Omega_m$ (flat $\Lambda$CDM, other parameters fixed) are fitted to the nine windows $0.2\leq z_0\leq1.0$ together, with $b$ and $N$ free for every window. The data vector of the joint fit has 243 elements and its covariance contains the blocks between windows; neighboring windows are correlated at up to 0.8 in $\sigma_8$. The uncertainty of the kernels enters the joint fit as the covariance of the model vector over 300 joint draws of the kernels, added to that of the data. The kernels were measured with DESI biases that assume the fiducial cosmology, and in another cosmology the same measurement corresponds to the kernel $R(z)\,[\bar w_{\rm fid}(z)/\bar w(z)]^{1/2}$, with $\bar w$ the matter power per unit redshift summed over the multipoles of the slices; this is applied.

For the per-window fits we first fix $r(z)$ to its full-overlap best fit. We omit each of 32 equal-area regions of the accepted SPHEREx sky in turn, remeasure the lensing cross-spectra and map auto-spectra with the corresponding masks, and refit $\sigma_8$. Their delete-one jackknife gives the statistical covariance. To propagate response uncertainty we hold the measured full-area spectra fixed and draw the kernels of all windows together as combinations of the jackknife samples of the response fit (appendix~\ref{app:kernel}); the windows share the regions, so the draws keep the correlation between windows. We normalize each draw, refit the bias and white auto-power, and take the covariance of the fitted $\sigma_8$ values as the response contribution. We add the two covariance matrices, or equivalently their diagonal errors in quadrature. This prescription neglects a cross-covariance between the response calibration and the spectra on their common sky.

With the Gaussian kernels the response contribution is smaller than the statistical error for most windows: its standard deviation is 0.004 to 0.059 per window for $z_0=0.2$ to 1.0, against statistical errors of 0.018 to 0.080, and it is the larger of the two only at $z_0=0.8$ and 1.0. This is conditional on the form of the kernel. With one free value per DESI slice in place of the Gaussians the tails of the kernels are poorly constrained, and the same procedure then moves $\sigma_8$ by several tenths.

Only the shape $r(z)$ of the kernel enters these fits. Its amplitude was measured relative to DESI biases, which themselves assume an amplitude of the matter power, and it is not used: the bias of a map is fixed by its auto-spectrum together with its lensing cross-spectrum.

We restrict these fits to $z_0\leq1$, and leave out the window at $z_0=0.1$, which has a single band on linear scales. Beyond $z=1$, the kernels are several tenths wide in redshift, the bias of whatever the map responds to can change across the kernel, and we have no handle on it.

\section{Results}
\label{sec:results}

\begin{figure}[t]
\centering
\includegraphics[width=\linewidth]{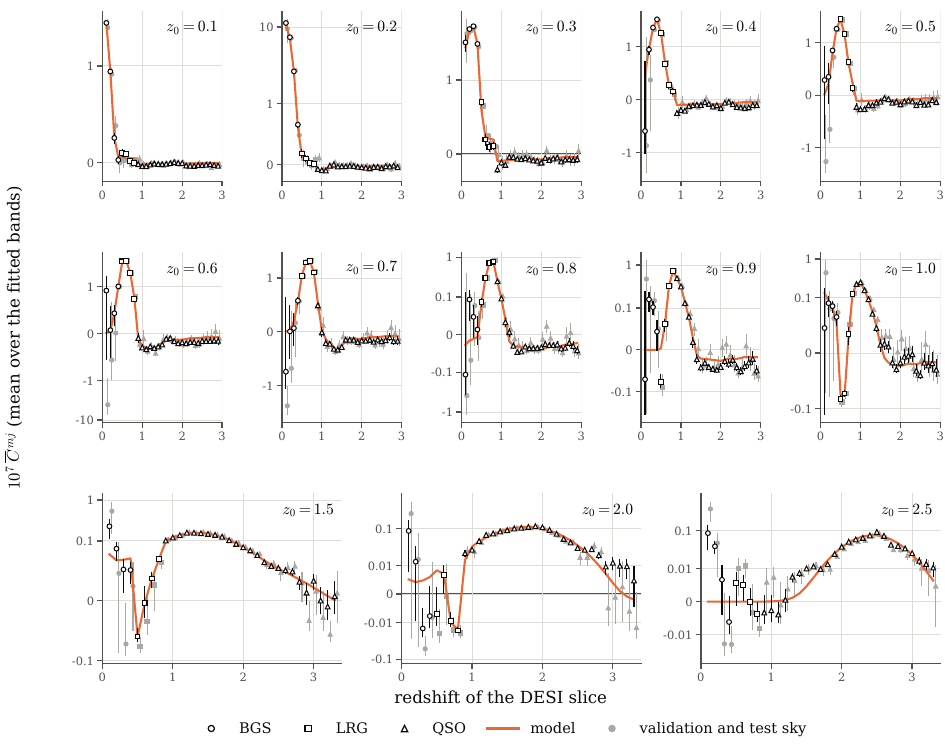}
\caption{The measurement of the redshift response of the penalized maps: cross-power of each map with each DESI slice, averaged over the fitted bands of the slice ($30\leq\ell$, $k<0.25\,h\,{\rm Mpc}^{-1}$) with mode-count weights, against the redshift of the slice, and the fitted model of equation~(\ref{eq:dj}). The vertical axis is linear near zero and logarithmic beyond, to show the slices far from the window, where the model is magnification with coefficients from the literature. Error bars are from the model covariance. Black: the whole DESI overlap, on which the model is fitted. Gray: the same measurement on the validation and held-out areas alone, which the networks did not train on.}
\label{fig:slices}
\end{figure}

\begin{figure}[t]
\centering
\includegraphics[width=\linewidth]{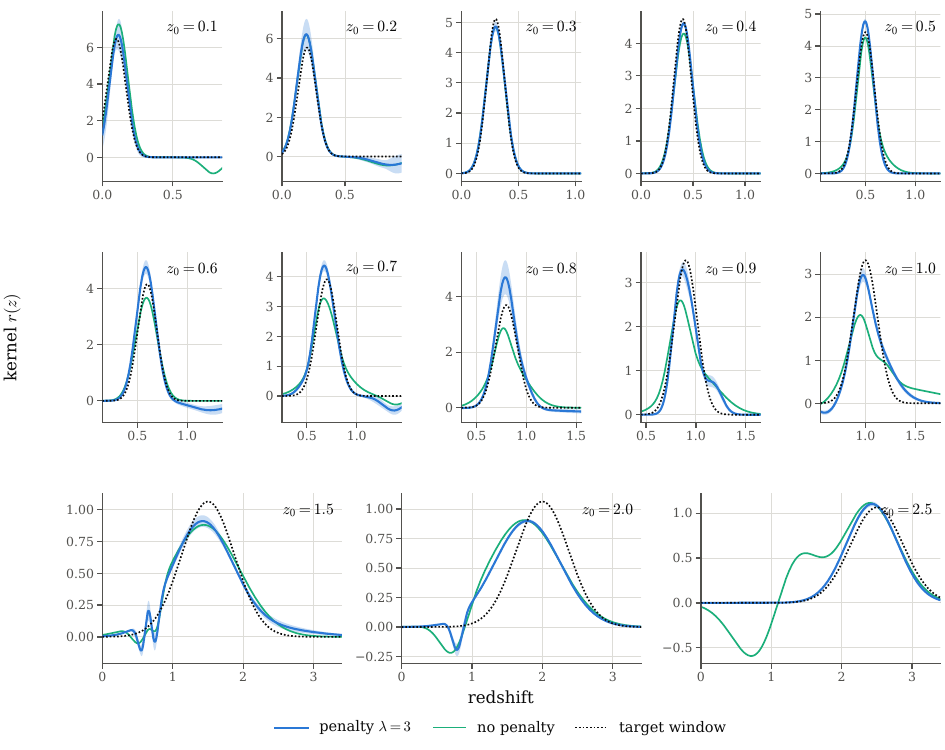}
\caption{Redshift kernels $r(z)$ of the thirteen maps, normalized to unit integral: the Gaussian sums of equation~(\ref{eq:gauss}) fitted to the cross-spectra with the DESI slices, for the networks trained with the off-window penalty (blue; the band is the jackknife error) and without it (green). Dotted: the window of the target. All kernels are fitted on the whole DESI overlap.}
\label{fig:kernels}
\end{figure}

\begin{table}[t]
\centering
\caption{The fits of the redshift response of the thirteen penalized maps (section~\ref{sec:nz}): number of Gaussians retained, number of band powers, degrees of freedom (four parameters per Gaussian), $\chi^2$ with the model covariance, and the probability of a larger $\chi^2$.}
\label{tab:fits}
\vspace{0.6em}
\begin{tabular}{cccccc}
\hline
$z_0$ & Gaussians & band powers & dof & $\chi^2$ & $p$ \\
\hline
0.1 & 1 & 1292 & 1288 & 1173.0 & 0.99 \\
0.2 & 2 & 1292 & 1284 & 1249.1 & 0.75 \\
0.3 & 1 & 1292 & 1288 & 1275.0 & 0.60 \\
0.4 & 1 & 1292 & 1288 & 1241.1 & 0.82 \\
0.5 & 1 & 1292 & 1288 & 1277.7 & 0.58 \\
0.6 & 2 & 1292 & 1284 & 1275.4 & 0.56 \\
0.7 & 3 & 1292 & 1280 & 1253.2 & 0.70 \\
0.8 & 3 & 1292 & 1280 & 1250.3 & 0.72 \\
0.9 & 3 & 1292 & 1280 & 1342.7 & 0.11 \\
1.0 & 3 & 1292 & 1280 & 1314.8 & 0.24 \\
\hline
1.5 & 4 & 1508 & 1492 & 1540.0 & 0.19 \\
2.0 & 2 & 1508 & 1500 & 1560.1 & 0.14 \\
2.5 & 1 & 1508 & 1504 & 1535.3 & 0.28 \\
\hline
\end{tabular}
\end{table}

Figure~\ref{fig:slices} shows the measurement of the redshift response: the cross-power of each map with every DESI slice, and the model of equation~(\ref{eq:dj}) fitted to it. Table~\ref{tab:fits} lists the fits. One Gaussian is retained at $z_0=0.1$, 0.3, 0.4, 0.5 and 2.5, two at $z_0=0.2$, 0.6 and 2.0, three at $z_0=0.7$ to 1.0 and four at $z_0=1.5$. The condition on the absolute quality of a fit acts once, at $z_0=1.0$, where it leads to three Gaussians. All thirteen fits are statistically acceptable.

The kernels that follow from these fits are in figure~\ref{fig:kernels}, which is the main result. For every window up to $z_0=1.0$ the kernel peaks at the redshift that was asked for. The maps were asked to correlate with galaxies selected in a window, and the kernel shows that they do so by responding to matter in that window and little else.

Little else is not nothing. Five of the narrow maps, those at $z_0=0.2$, 0.6, 0.7, 0.8 and 1.0, respond with the opposite sign to structure far from their window. These negative components are 4 to 11\% of the peak of the kernel in depth, but they are wide and carry up to a quarter of its integral. The corresponding dips of the cross-power are present in the validation and held-out areas as well (gray points in figure~\ref{fig:slices}), so this is a property of the maps and not of the training area. In the quasar slices they add to the negative cross-power that magnification produces behind every low-redshift window, and the two can be separated only to the extent that the magnification coefficients are known.

\begin{figure}[t]
\centering
\includegraphics[width=\linewidth]{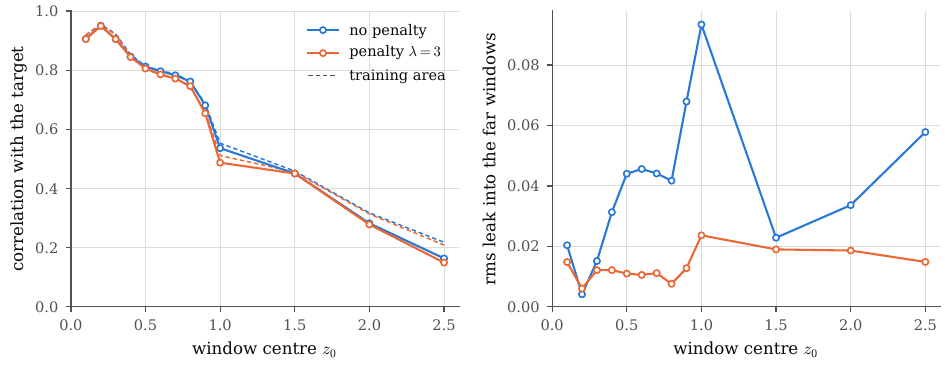}
\caption{Left: correlation coefficient between each map and its DESI target on the validation area (points) and on the training area (dashed), averaged over the bands of the loss; the shot noise of the target is not removed. Right: the leak, i.e.\ the rms over the far windows of the correlation of a map with the part of their targets that is orthogonal to its own target, on the validation area.}
\label{fig:scores}
\end{figure}

The penalty matters. Without it the kernels are wider from $z_0=0.4$ upwards and acquire tails.
With the penalty the leak (right panel of figure~\ref{fig:scores}) is visibly smaller and the kernels are better behaved. We use the penalized maps in what follows.

The scores of figure~\ref{fig:scores} fall from 0.95 at $z_0=0.2$ to 0.49 at $z_0=1.0$. They are correlations with a target that contains shot noise, and the targets become sparser with redshift, so the decline overstates the loss of fidelity: on large scales the cross-spectrum of a map with its target is, to within a few percent, the geometric mean of the two auto-spectra once the white components of the spectra are removed, as shown at the end of this section.

A first test of generalization uses the DESI overlap itself. The kernels are fitted on the whole overlap, 71\% of which is training area. We compare the fitted model, with no parameter adjusted, with the cross-spectra measured on the validation and held-out areas alone, the gray points of figure~\ref{fig:slices}: $\chi^2$ is between 1167 and 1301 for the 1,292 band powers of each narrow map. If the response and the white part are each given one free factor, the factor of the response is between 0.89 and 1.05 for $z_0=0.2$ to 1.0, with errors of 0.05 to 0.08: the response of these maps on sky that the networks have not seen is the one found on the whole overlap. For the broad windows the factor is $0.99\pm0.05$, $0.87\pm0.09$ and $0.29\pm0.17$. At $z_0=2.5$ the response found on the whole overlap is thus to a large part a property of the training area, the memorization seen in the null test of section~\ref{sec:loss}, and the kernel of this map in figure~\ref{fig:kernels} is to be read with this in mind.

\begin{figure}[t]
\centering
\includegraphics[width=\linewidth]{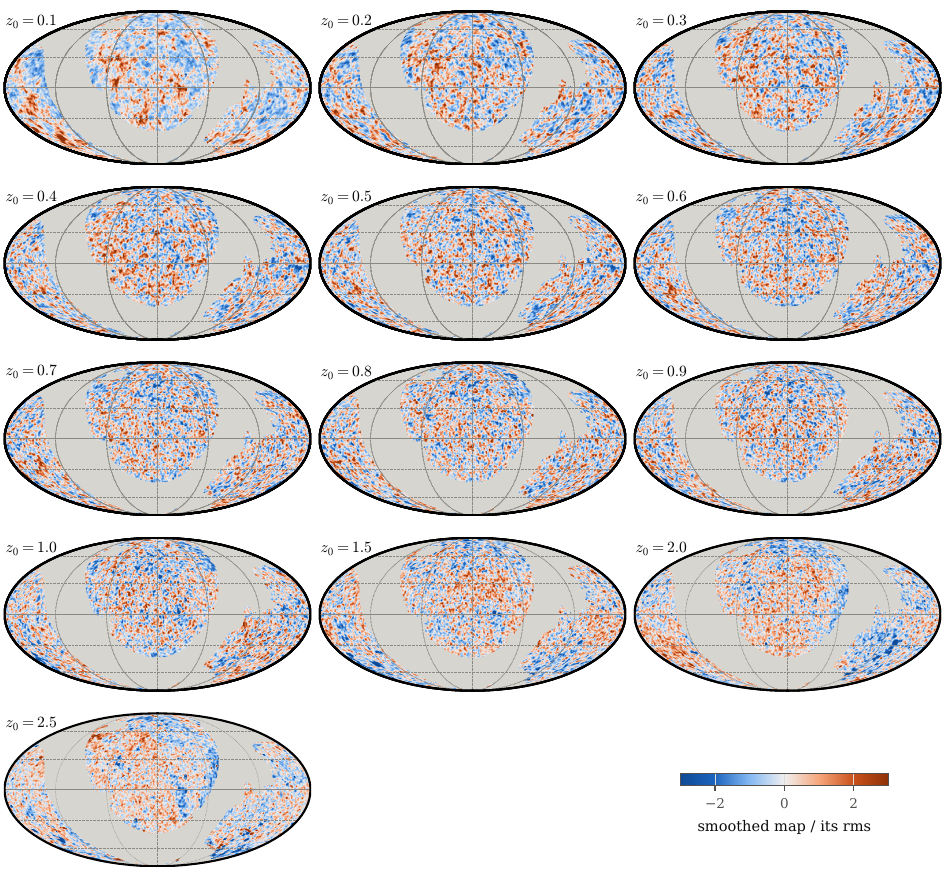}
\caption{The thirteen penalized maps on the sky used for the power spectra, with the six templates of section~\ref{sec:spectra} projected out, smoothed with a Gaussian of $1.5^\circ$ FWHM, each in units of its rms. The projection is the weighted least-squares fit on the whole sky used that the estimator of the power spectra applies, done before the smoothing. Equatorial coordinates as in figure~\ref{fig:areas}.}
\label{fig:maps}
\end{figure}

The maps themselves are shown in figure~\ref{fig:maps}, with the templates of section~\ref{sec:spectra} projected out as they are for the power spectra. At $z_0\geq0.3$ they look as maps of large-scale structure should, with no visible imprint of the DESI footprint or of the Galactic plane. The lowest-redshift maps show large structures that likely follow our immediate extragalactic neighborhood. Squinting, one can see the sizes of the features decreasing with redshift, as expected from the increasing distance.
The maps beyond $z=1$ show gradients across the sky, which are likely unexplained systematics in the data. The lowest multipole used for the power spectra is 30.

The projection of the templates removes a part of these gradients and not all of them: without it (not shown) the $z_0=2.5$ map shows significant visual imprints, while the contrast between the northern and the southern sky at $z_0=1.5$ and 2.0 is there with and without it. For $z_0=0.2$ to 1.0 the projection changes little.

\begin{figure}[t]
\centering
\includegraphics[width=0.8\linewidth]{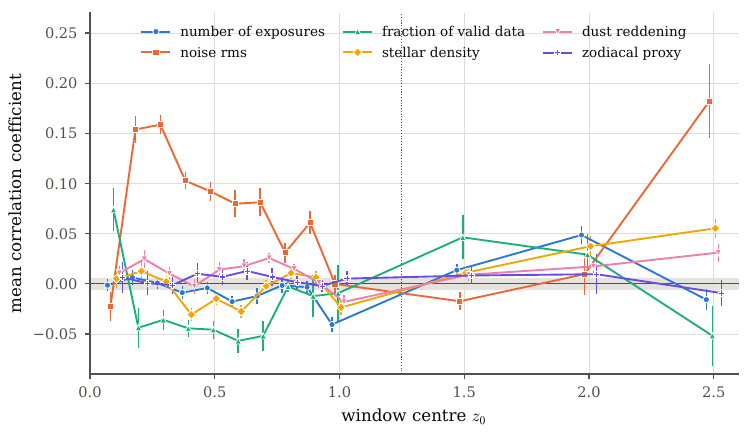}
\caption{Correlation of the thirteen penalized maps, as made, with the six templates that are projected out for the power spectra, on the whole sky used: the coefficient $C_\ell^{mT}/(C_\ell^{mm}C_\ell^{TT})^{1/2}$ of map $m$ and template $T$, averaged over the thirteen bands with $30\leq\ell<310$. Error bars are from a jackknife over 40 regions of the sky, and the points of the six templates are slightly displaced in $z_0$ for clarity. The gray band is the standard deviation of this average for two uncorrelated Gaussian fields, 0.006. The dotted line separates the ten narrow windows from the three broad ones. The noise rms is the rms of the noise-scaled spectra, and the zodiacal proxy is the inverse sine of the ecliptic latitude.}
\label{fig:templates}
\end{figure}

How strongly the maps follow the templates is shown in figure~\ref{fig:templates}, as the correlation coefficient on large scales between each map, before any projection, and each template. The largest correlations are with the noise level of the data and with the fraction of valid data; all others are below 0.06 in absolute value, and the zodiacal proxy is compatible with zero in every window.
The projection takes out 6\% of the variance of the $z_0=0.1$ map on the pixel scale and 2\% or less for all other windows.

\begin{figure}[t]
\centering
\includegraphics[width=\linewidth]{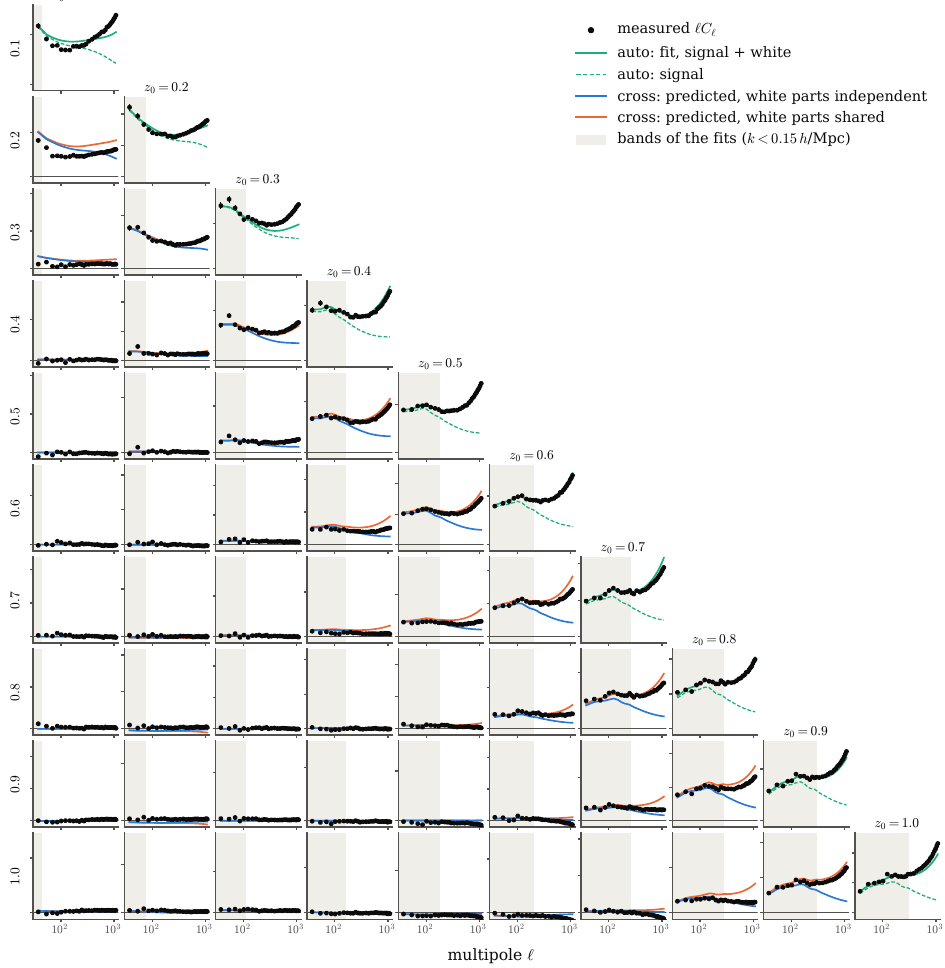}
\caption{Auto-spectra (diagonal) and cross-spectra (below) of the ten penalized maps with $z_0\leq1$ on the whole sky, as $\ell\,C_\ell$. Green: fit of the auto-spectrum, clustering with the fitted kernel plus a white term. Note that fits were done on linear scales and therefore do not necessarily go through the points at higher $\ell$ (notably for $z_0=0.3$). For the cross-spectra the lines are predictions, not fits: clustering alone, from the two fitted amplitudes and the overlap of the two kernels (blue), and with the white terms of the two maps added at the same overlap (orange).  We expect the actual correlated noise to lie between the two extrema and that is indeed mostly the case.
The vertical range of a cross panel is the geometric mean of the ranges of its two auto panels, so that the suppression of the cross-spectrum can be read off.}
\label{fig:spectra_triangle}
\end{figure}

\begin{figure}[t]
\centering
\includegraphics[width=0.8\linewidth]{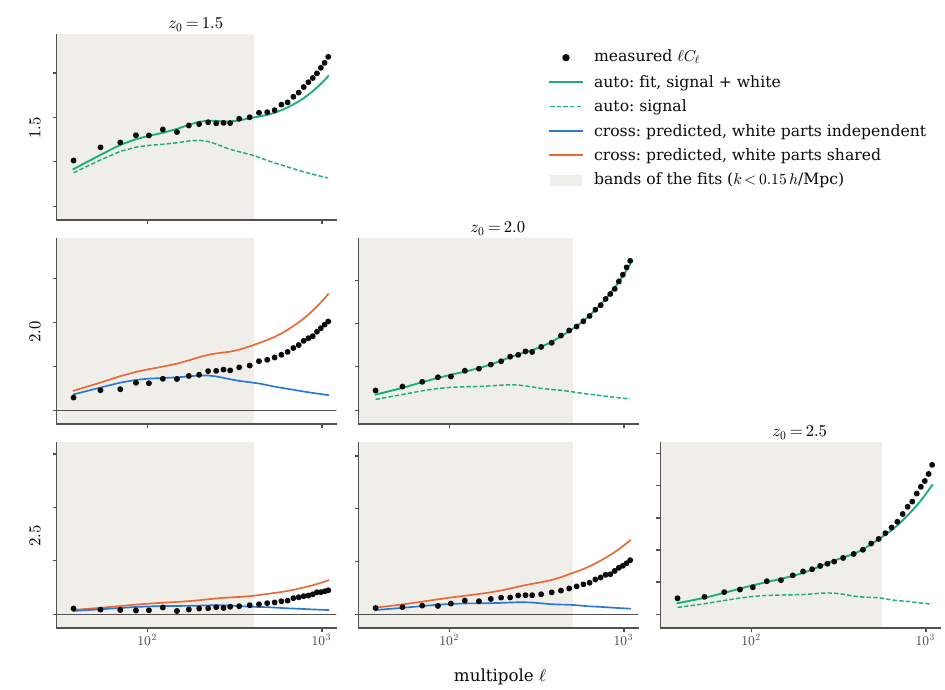}
\caption{The same as figure~\ref{fig:spectra_triangle} for the three broad windows with $z_0>1$.}
\label{fig:spectra_broad}
\end{figure}

\begin{figure}[t]
\centering
\includegraphics[width=\linewidth]{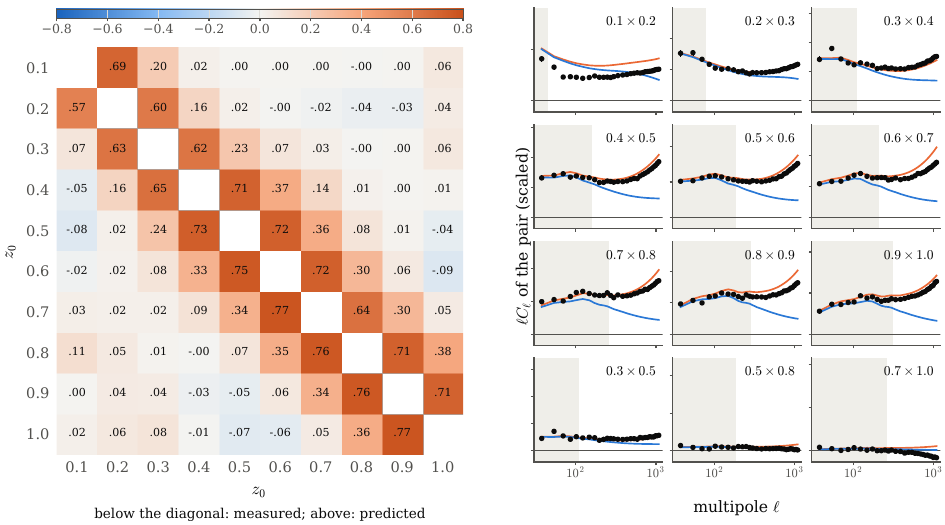}
\caption{Left: correlation coefficients between the ten penalized maps with $z_0\leq1$ on the bands with $k<0.15\,h\,{\rm Mpc}^{-1}$, measured (below the diagonal) and predicted from the fitted clustering amplitudes and the overlap of the kernels (above). Right: $\ell\,C_\ell$ of the neighboring pairs and of three distant pairs, with the predictions for clustering alone (blue) and with the white terms added at the same overlap (orange); gray marks the bands used on the left.}
\label{fig:spectra_matrix}
\end{figure}

The spectra between the maps (figure~\ref{fig:spectra_triangle} for the windows $z_0\leq1$, figure~\ref{fig:spectra_broad} for the three broad ones, and figure~\ref{fig:spectra_matrix}) test the kernels without DESI. Neighboring windows overlap by construction, and on large scales their maps are correlated at 0.6 to 0.8, close to what the clustering amplitudes and the overlaps of the kernels predict; pairs more than two windows apart are correlated at less than 0.11 in absolute value. On small scales the cross-spectra of neighbors lie between the prediction for clustering alone and the prediction in which the white terms of the two maps are shared as the kernels are. The white term of a map is therefore not noise in the usual sense. It is, at least in part, the shot noise of the sources that the map responds to, and neighboring maps respond to some of the same sources.

\begin{figure}[t]
\centering
\includegraphics[width=\linewidth]{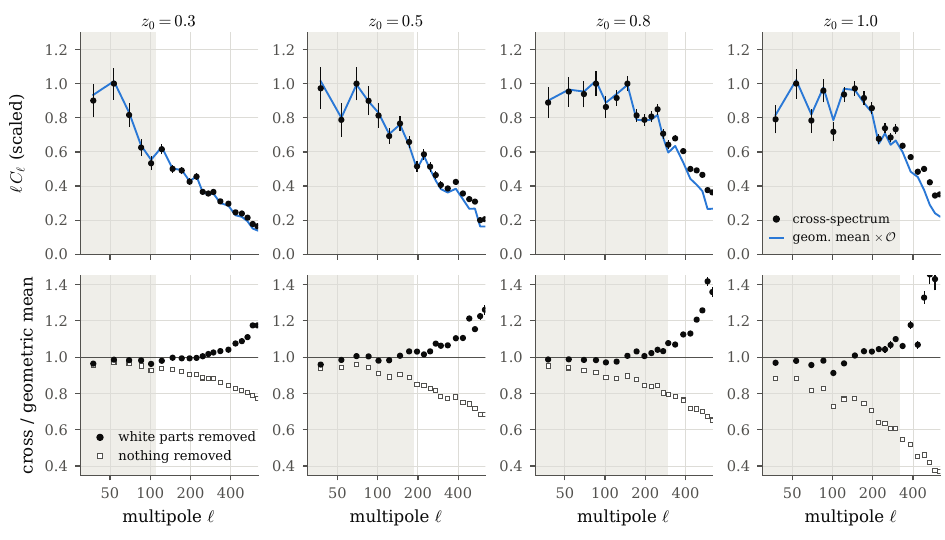}
\caption{The penalized maps against their own DESI targets on the DESI overlap, for four windows. Top: $\ell$ times the cross-spectrum of map and target (points) and $\ell$ times the geometric mean of the auto-spectra of the map and of the target, multiplied by the overlap factor $\mathcal{O}$ of the two redshift kernels (line). From each of the three spectra its own white component $N$ has been removed, taken as its lowest band power at $\ell>900$. $\mathcal{O}$ is 1 for identical kernels; here it is 0.994, 0.999, 0.995 and 0.989. Bottom: the ratio of points to line (filled), and the same ratio with no white component removed (open). Gray marks $k<0.15\,h\,{\rm Mpc}^{-1}$.}
\label{fig:rho}
\end{figure}

\paragraph{Maps against their targets.} A last test compares each map with its own training target, spectrum by spectrum, on the DESI overlap (figure~\ref{fig:rho}). If the map and the target are linearly biased tracers of the matter in the same window, their cross-spectrum equals the geometric mean of their two auto-spectra. We multiply the geometric mean by the overlap factor $\mathcal{O}=\int r\,W\,w\,dz\,/\,(\int r^2w\,dz\int W^2w\,dz)^{1/2}$ of the fitted kernel $r$ of the map and the window $W$ of the target, which is between 0.99 and 1 for $z_0=0.2$ to 1.0. The equality holds for the clustering only. Each of the three spectra also contains a white component: the auto-spectrum of the map contains the noise of the data and the shot noise of the sources to which the map responds, the auto-spectrum of the target the shot noise of the galaxies, and the cross-spectrum the shot noise of the sources that the two have in common, since the light of the target galaxies is in the SPHEREx data. We take each level from its own spectrum, as the lowest band power at $\ell>900$.

With the three white components removed, the cross-spectrum and the geometric mean agree on linear scales, as they should if the biasing is linear there. The bottom panels of figure~\ref{fig:rho} show their ratio, the cross-correlation coefficient of map and target. It converges on the largest scales whether or not the white components are removed, although to a value a few percent below unity. This may be due to systematic effects in DESI as well as in SPHEREx.

\section{Cross-correlating with CMB lensing}
\label{sec:lensing}

\begin{figure}[t]
\centering
\includegraphics[width=\linewidth]{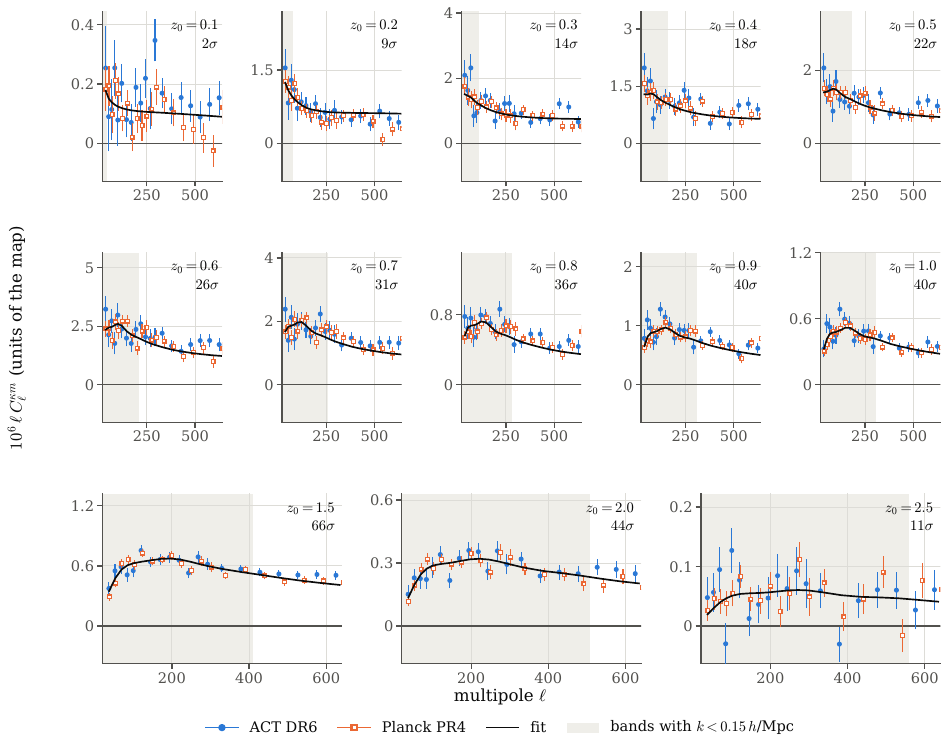}
\caption{Cross-spectra of the thirteen penalized maps with the lensing convergence of ACT DR6 and Planck PR4 on the whole sky, as $10^6\,\ell\,C_\ell^{\kappa m}$ in the units of each map. Gray: the bands with $k<0.15\,h\,{\rm Mpc}^{-1}$. For $z_0\leq1$ the lines are the fit of section~\ref{sec:s8method} to those bands. For the three broad windows the line is the shape that the fitted kernel predicts, with one free amplitude fitted to the gray bands; it is drawn to guide the eye, and these windows enter no fit of $\sigma_8$. The number in each panel is the significance of the detection on the gray bands, for ACT and Planck outside the ACT mask together.}
\label{fig:lensing}
\end{figure}

Figure~\ref{fig:lensing} shows the cross-spectra with the two lensing maps. On the bands with $k<0.15\,h\,{\rm Mpc}^{-1}$, with ACT and Planck outside the ACT mask combined, the null hypothesis of no correlation is rejected at $2.4\sigma$ at $z_0=0.1$, rising to $40\sigma$ at $z_0=1.0$, and at 66, 44 and 11$\sigma$ for the three broad windows. The significance rises with redshift because the lensing kernel does and because the same $k$ reaches more modes. The windows are not independent: neighboring kernels overlap and all windows share the noise of the lensing maps. With the covariance between the windows taken into account, the ten narrow windows together are detected at $52\sigma$ and all thirteen at $79\sigma$.

The correlation continues well into the non-linear regime, where we do not model it. With all 33 bands, $30\leq\ell\leq1535$, the detection of single windows rises to between $14\sigma$ at $z_0=0.1$ and $56\sigma$ at $z_0=0.9$, and to 84, 50 and 13$\sigma$ for the broad windows; the ten narrow windows together are detected at $81\sigma$ and all thirteen at $110\sigma$. For the combined numbers we fit to each window one amplitude of the shape that its kernel predicts with the non-linear matter power spectrum, which serves here as a matched filter and not as a model. The covariance of the amplitudes is the Gaussian one of section~\ref{sec:spectra} among the narrow and among the broad windows, and that of the simulated lensing reconstructions between the two groups. A test that assumes no shape, $\chi^2$ of all band powers of all windows against zero with the covariance built in the same way, gives the same significance: $\chi^2=12{,}990$ for 858 band powers, against a mean of 851 and a scatter of 41 for the 200 simulations. Whatever the limitations of the high-redshift maps as redshift slices, they are maps of matter. On the linear bands the amplitudes fitted to ACT and to Planck separately agree to 6\% or better, except at $z_0=0.8$ and 0.9, where the ACT amplitude is higher by 11 and 8\%, about twice the statistical error of the difference.

\begin{figure}[t]
\centering
\includegraphics[width=\linewidth]{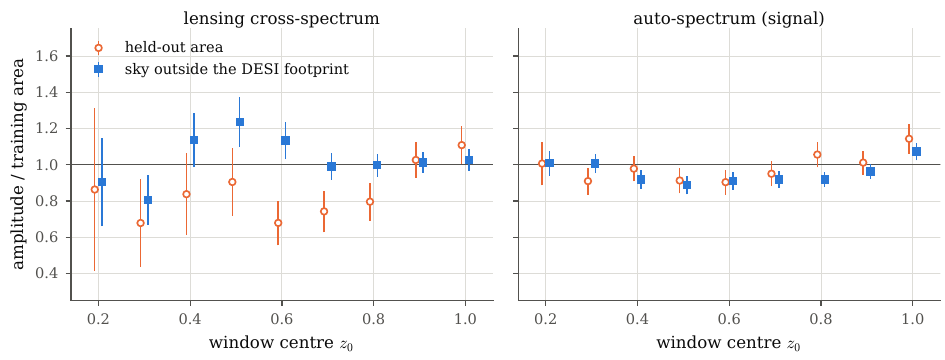}
\caption{Test of generalization. Amplitude of the lensing cross-spectrum (left) and of the clustering part of the auto-spectrum (right) of the penalized maps on the held-out area and on the sky outside the DESI footprint, relative to the training area. All areas are fitted with the same kernel.}
\label{fig:generalisation}
\end{figure}

\paragraph{Generalization.} The lensing maps allow a test that DESI cannot provide: whether the maps mean the same thing where the network was never trained and where no spectroscopy exists. We fit equation~(\ref{eq:model}) separately on the training area, on the held-out area and on the sky outside the DESI footprint, with the same kernel, and compare the amplitudes (figure~\ref{fig:generalisation}). Averaged over the windows $0.2\leq z_0\leq1.0$, with the correlation between windows taken into account, the lensing amplitude relative to the training area is $0.88\pm0.08$ on the held-out area and $1.02\pm0.05$ outside the DESI footprint, and the clustering amplitude of the auto-spectrum is $0.98\pm0.05$ and $0.95\pm0.03$.

\begin{figure}[t]
\centering
\includegraphics[width=0.8\linewidth]{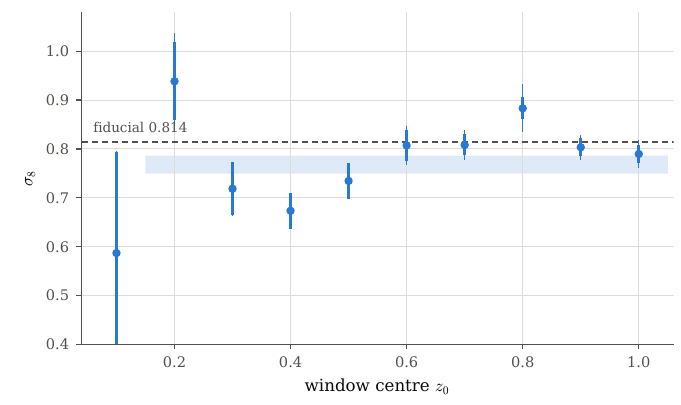}
\caption{$\sigma_8$ from each window separately, penalized maps on the whole sky, ACT together with Planck outside the ACT mask, from the lensing cross-spectrum and the auto-spectrum of each map. Thick error bars are the statistical errors from 32 deletions of the sky, thin ones include the uncertainty of the kernel. The band is the mean over $0.2\leq z_0\leq1.0$ with the covariance between windows; the dashed line is the fiducial value. The lower error bar at $z_0=0.1$ continues below the range shown; this window does not enter the mean.}
\label{fig:sigma8}
\end{figure}

\paragraph{$\sigma_8$ per window.} Figure~\ref{fig:sigma8} shows the result of the fits of section~\ref{sec:s8method}. The fits are acceptable up to $z_0=0.7$, with $\chi^2$ between 6 and 38 for 6 to 30 degrees of freedom, and poor for the three highest windows, which have the most bands and the smallest errors: $\chi^2=63$, 64 and 59 for 33, 36 and 36 degrees of freedom at $z_0=0.8$, 0.9 and 1.0. The mean over $0.2\leq z_0\leq1.0$ is $\sigma_8=0.768\pm0.018$, where the error includes the correlation between windows; its statistical part is 0.015 and the part from the kernels 0.010. 
 The fiducial value is 0.814, 2.5 standard deviations higher. Our value is consistent with cross-correlations of DESI luminous red galaxies with the same lensing maps over $0.4<z<1$, which also find a growth amplitude 5 to 7\% below the prediction of the primary CMB, at about $2\sigma$~\cite{2407.04607,2407.04606}. The nine values are, however, not consistent with each other within their errors. With the full covariance between the windows, in which neighbors are correlated at up to 0.8, $\chi^2$ about the mean is 28.6 for 8 degrees of freedom. The probability of a larger value is $3\times10^{-3}$ once the noise of this covariance, whose statistical part is estimated from 32 deletions of the sky, is taken into account. The most likely culprits are insufficiently accurate modeling of the response function and a bias evolution across the redshift range.  However, it is also logically possible that the universe is not $\Lambda$CDM and that these measurements are indicating real deviations from fiducial cosmology. 

\begin{figure}[t]
\centering
\includegraphics[width=0.62\linewidth]{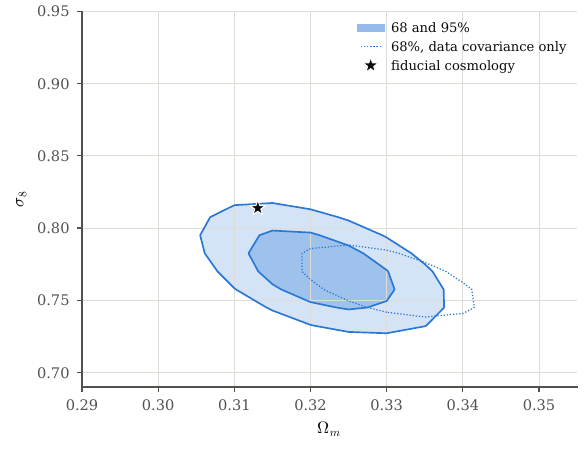}
\caption{$\sigma_8$ and $\Omega_m$ from the penalized maps of the windows $0.2\leq z_0\leq1.0$ together, on the whole sky, from their lensing cross-spectra and auto-spectra. Contours enclose 68 and 95\% ($\Delta\chi^2=2.30$ and 6.18, with the bias and the white term of every window profiled where they are free). The covariance contains the measurement covariance between windows and the uncertainty of the kernels; the dotted contour is the 68\% region with the measurement covariance alone. The contours demonstrate the method and its statistical power; the assumptions of the model have not been tested at this level (see text).}
\label{fig:contour}
\end{figure}

\paragraph{$\sigma_8$ and $\Omega_m$.} Figure~\ref{fig:contour} shows the joint fit of section~\ref{sec:s8method} to the nine windows $0.2\leq z_0\leq1.0$. It gives $\sigma_8=0.770\pm0.018$ and $\Omega_m=0.321\pm0.006$, with $\chi^2=275$ for 223 degrees of freedom. The fiducial point lies inside the 95\% contour ($\Delta\chi^2=5.4$), and at the fiducial $\Omega_m$ the fit gives $\sigma_8=0.782\pm0.016$. The uncertainty of the kernels hardly widens these errors, but the fit needs it: with the measurement covariance alone $\chi^2$ is 362 and the best fit moves to $\sigma_8=0.763\pm0.017$ and $\Omega_m=0.330\pm0.008$. The constraint on $\Omega_m$ comes from the shape of the spectra, the auto-spectra in particular, at fixed $h$, $\omega_b$ and $n_s$ and under the assumption of a constant bias plus a white term per window. We have not tested these assumptions at the level of the statistical errors, and the scatter between the windows suggests that they do not hold at that level. We present the contours as a demonstration of the method and of its statistical power, which is at the level of a few percent.

\section{Effective number densities}
\label{sec:neff}

\begin{figure}[t]
\centering
\includegraphics[width=\linewidth]{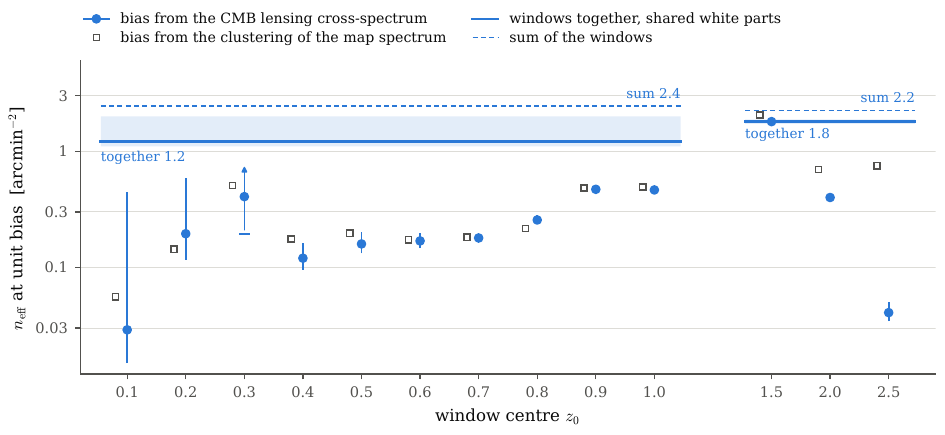}
\caption{Effective surface density of the penalized maps for a tracer of unit bias, $n_{\rm eff}=b^2/N$, with $N$ the white part of the auto-spectrum of the map on the whole sky. Filled: $b$ from the lensing cross-spectrum at the fiducial cosmology. Open: $b$ from the clustering part of the auto-spectrum. For $z_0\leq0.3$ the linear bands do not determine $N$ and the interval reflects its allowed range; an arrow marks an interval that is open upwards. Solid lines: the windows of a group combined with the white power that they share, with the 68\% range of the draws; dashed: the sum of the windows.}
\label{fig:neff}
\end{figure}

How many galaxies are these maps worth? A galaxy sample of bias $b_g$ and surface density $\bar n$ has the auto-spectrum $b_g^2\,C^{\delta\delta}_\ell+1/\bar n$. A map with bias $b$ and white auto-power $N$ (equation~\ref{eq:model}) has, mode by mode, the signal-to-noise ratio of a sample of unit bias with the density
\begin{equation}
n_{\rm eff}=\frac{b^2}{N}\,.
\label{eq:neff}
\end{equation}
For $N$ we take the white part of the auto-spectrum of the map on the whole sky from the fits of section~\ref{sec:s8method}. It holds everything in the map that does not cluster: the shot noise of the sources, the noise of the instrument and whatever else the transformation lets through. For $b$ we take the amplitude of the lensing cross-spectrum at the fiducial cosmology, with the fitted shape $r(z)$ of the kernel.

Figure~\ref{fig:neff} shows the result. The bias can be taken either from the fit to the auto-spectrum or, more robustly, from the cross-correlation with CMB lensing. The two largely agree, except for the wide windows at high redshift.

The densities of the windows do not add, because neighboring windows are heavily correlated. We scale the maps to unit bias, take the white power between two maps to be their correlation coefficient at $\ell>900$, where the spectra are close to white, times the geometric mean of their white parts, and look for the sum of the maps with non-negative weights that has the least white power; its inverse is the density of the group. For the ten windows $z_0\leq1$ it is 1.2~arcmin$^{-2}$, with 68\% of the draws of the biases and white parts between 1.1 and 2.0, where the naive sum of the windows is 2.4. For the broad windows it is 1.80~arcmin$^{-2}$, that of the $z_0=1.5$ map alone: the other two add more white power than signal. On the 25,085~deg$^2$ of sky used this corresponds to $1.1\times10^8$ sources of unit bias below $z=1$ and $1.6\times10^8$ above. These are effective numbers and not counts of objects: a source of bias $b$ enters with the weight $b^2$, and sources that the transformation weights unequally count for less than their number.

\section{Conclusions}
\label{sec:conclusions}

In this paper we have demonstrated a new approach toward making redshift slices from maps of the sky at a sufficient number of wavelengths. A local, non-linear function of the spectral cube with 90,000 parameters, trained to correlate with DESI galaxies in a redshift window, transforms the SPHEREx spectral cube map into a new map whose response to matter is concentrated in a targeted redshift window; some of the maps also respond, with the same or the opposite sign, to structure at other redshifts, but at a much lower level. The response was measured, not assumed, with the same spectroscopic sample in fine slices and with the magnification of the slices taken into account. A penalty in the loss is able to suppress the response outside the window. The transformation carries over to sky that it has not seen: the kernels fitted on the whole DESI overlap describe its validation and held-out parts without adjustment, and on the 14,000~deg$^2$ outside the footprint the lensing cross-spectra and the auto-spectra of the maps have the amplitudes found inside. The maps have been further validated by cross-correlation with CMB lensing maps, which is detected, in aggregate, at $110\sigma$, of which $79\sigma$ come from linear scales.

The main advantage of this method is that the maps can be built over the entire SPHEREx coverage without the need to rely on another photometric survey. At the same time, one needs to deal with one survey's worth of systematics rather than two. The maps have a high statistical signal-to-noise ratio and can recover the cosmological parameters $\sigma_8$ and $\Omega_m$ at the percent level. In terms of noise power, these maps are equivalent to a survey of 25,000~deg$^2$ with about 270 million galaxies of unit bias and well-known redshifts.

The main fundamental disadvantage is that the map response does not correspond to any physical tracer: it is a black-box local non-linear transformation of the linear matter field. It can be positive or negative across the redshift range. It cannot be used to constrain local non-Gaussianity~\cite{0710.4560}, because its response to the potential, $b_\phi$, cannot be derived from its linear bias. Additionally, we find that the map noise power correlates with the Poisson noise of the underlying galaxy field (i.e.\ there is shared noise power in the cross-correlation with DESI galaxies). For a pair of tracers made of objects, the correlated Poisson contribution can be estimated to a high precision by counting the objects in common; in our case it has to be fitted, which increases the uncertainty of the redshift distribution.

The method, as outlined, suffers from several technical deficiencies. First, we start from the SPHEREx spectral cube rather than raw data. This means that we have already lost a significant amount of signal-to-noise. Second, the method relies on the hierarchy of the HEALPix pixelization. Each output pixel of $N_{\rm side}=2048$ is derived from the $8\times8$ pixels of $N_{\rm side}=16384$ that it contains. Not only are neighboring pixels not taken into account, the shape of a HEALPix pixel also varies across the sky, a fact that our neural network blissfully ignores. A more principled method would start with the raw data and feed the network data that correctly and fully respect the symmetries of the celestial sphere.

We also find that the fitting of the response is quite fragile. The weak lensing magnification needs to be taken into account, and the response needs to be fitted with a suitably regularized function whose uncertainty needs to be propagated. We have fitted a set of Gaussians and used somewhat hand-wavy conditions for deciding how many components to keep. Note that naively marginalizing over a model whose complexity is not warranted by the data will also lead to biased results. A more principled approach that incorporates Bayesian model selection is a clear direction for future work.

For very narrow redshift kernels it is probably acceptable to assume that the response has a constant bias across its band. However, we found that many of the redshift bins are plagued, at the level of several percent, with secondary components, whose bias is unknown and almost certainly not equal to the bias of the main component.

For these reasons, we are not confident in our cosmological fits. The statistical power is there: the lensing cross-spectra are detected at up to $40\sigma$ per window below $z=1$, and the error of $\sigma_8$ from nine windows is 2.3\%. But the values from the individual windows scatter by more than their errors allow. We have presented the measurement so that these can be judged and scrutinized, but we regard this work as exploratory.

Finally, this method can, in principle, be applied to any set of input maps. It could even be applied to a classical photometric survey with a few bands, where the neural network would take the roles of object detection, flux measurement and photometric redshifts all at once. However, we think it is most promising in cases where the data are naturally of low resolution or very large depth, to the point that source confusion is best viewed as an endemic feature of the dataset.

\section*{Reproducibility}

This work relied heavily on artificial intelligence for code development, data analysis and figure making, in particular Anthropic Fable 5.2 and OpenAI Astra 6.2. The author remains solely responsible for the content. To reproduce this work or take it as a starting point, point your agent at \url{https://github.com/slosar/SphereXPump}.

This paper is not published in any peer-reviewed journal. Citations should point to the arXiv preprint server, which holds the authoritative version.

\acknowledgments

The author acknowledges useful conversations with Oliver Dor\'e and Uro\v{s} Seljak. Computations in this work were done on NERSC. This publication makes use of data products from the Spectro-Photometer for the History of the Universe, Epoch of Reionization and Ices Explorer (SPHEREx), which is a joint project of the Jet Propulsion Laboratory and the California Institute of Technology, and is funded by the National Aeronautics and Space Administration. 

\bibliographystyle{JHEP}
\bibliography{main}

\appendix
\section{Technical details}
\label{app:kernel}

This appendix gives the details of the kernel fits of section~\ref{sec:nz}.

\paragraph{Slices and bands.} The reference slices are Gaussian windows of width 0.05 applied as weights to the galaxies and randoms of one tracer, centered on a grid of 0.1 in redshift: BGS at 0.1 to 0.4, LRG at 0.5 to 0.8, quasars from 0.9 to 2.9 for the narrow windows and to 3.3 for the broad ones. For a slice $j$ the field is the weighted count of galaxies minus that of the randoms, divided by the mean, and its selection $p_j(z)$ is the product of the window and the redshift distribution of the tracer, normalized to unit integral. Neighboring slices of a tracer share galaxies; this enters through the covariance and not through the model, which holds slice by slice. We average both fields to $N_{\rm side}=512$, weight by tracer completeness on the common footprint, and decouple the pseudo-spectra with NaMaster~\cite{1809.09603}. The bands are four multipoles wide from $\ell=30$ to 77, ten or twelve wide to $\ell=199$, and twenty wide beyond, so that the slice at $z_j=0.1$ supplies three bands on linear scales, which end at $\ell=43$ there, and eleven to $k=0.25\,h\,{\rm Mpc}^{-1}$. The band powers end at $\ell=800$.

\paragraph{Model.} The centers $\mu_k$ of the Gaussians are confined to the range of the slice centers and the widths to $0.04\,(1+\mu_k)\leq\sigma_k\leq4$. For given centers and widths the model is linear in the amplitudes $a_k$ and $n_k$, which are solved for exactly; the centers and widths are optimized from many starting points, at every slice center and at random. In the Limber projection~\cite{1953ApJ...117..134L,0809.5112} the magnification kernel of slice $j$ is
\begin{equation}
M_j(z)=\frac{3\Omega_m H_0^2}{2c^2}(1+z)\,\chi(z)\frac{d\chi}{dz}
\int_z^\infty dz'\,\big[5s(z')-2\big]\,p_j(z')\,\frac{\chi(z')-\chi(z)}{\chi(z')}\,.
\label{eq:mag}
\end{equation}
For the quasars $s=0.099$, 0.185 and 0.244 at $0.8\leq z<2.1$, $2.1\leq z<2.5$ and $z\geq2.5$~\cite{2512.17865}, so that $5s-2=-1.51$, $-1.08$ and $-0.78$. For BGS and LRG, ref.~\cite{2506.21677} gives the coefficient $\alpha$ of the lens magnification, with $5s-2=2(\alpha-1)$: $\alpha=0.94$, 1.62 and 2.19 for BGS at $z=0.1$ to 0.2, 0.2 to 0.3 and 0.3 to 0.4, and 2.54, 2.49 and 2.58 for LRG at 0.4 to 0.6, 0.6 to 0.8 and 0.8 to 1.1, which makes $5s-2$ about $+3$ for the LRGs. These values were derived for the full samples in broad bins, and we apply them at the redshift of each source.

\paragraph{Covariance.} The Gaussian covariance of the cross-spectra of a map $m$ with slices $a$ and $b$ needs four spectra: $C^{mm}$, $C^{ma}$, $C^{mb}$ and $C^{ab}$~\cite{1809.09603}. We use smooth models of them. For $C^{ma}$ this is equation~(\ref{eq:dj}) with the parameters of a first fit that uses the jackknife errors of the band powers and no correlations. For $C^{ab}$ it is the clustering of the two selections with the non-linear matter power and magnification, with one amplitude per slice, plus a white part; amplitude and white level of a slice are fitted to its measured auto-spectrum, and slices of one tracer share white power in proportion to the overlap of their weights. For $C^{mm}$ it is a non-negative combination of the clustering of the fitted response, the same multiplied by $\ell^{1/2}$ and $\ell$, a constant, and $\ell^{-1}$, $\ell^{-2}$ and $\ell^{-3}$, fitted to the measured spectrum; the map contains large-scale power that is not clustering and still adds to the variance of the cross-spectra. Averaged over wide ranges of multipole the models agree with the measured spectra to 9\% for the maps, and for the slices to 4\% above $\ell=80$ and 13\% below it on the whole overlap (10\% for the maps, 9\% and 19\% for the slices on its validation and held-out areas, where the same construction gives the errors of the gray points of figure~\ref{fig:slices}). Repeating the construction with the fits made with this covariance changes the errors by less than 0.2\% in the median, and the fitted kernels by much less than their errors.

The reason for the models is a bias. If the measured spectra are used, the term $C^{ma}C^{mb}$ of the covariance is a product of the data, and the measured $C^{ab}$ carries the same fluctuation, so that the covariance of the cross-spectra in one band contains $2\,d\,d^T/\nu$, where $d$ is the vector of the measured band powers of all slices and $\nu$ the number of modes. A fit with a covariance that contains the data is biased low~\cite{1994NIMPA.346..306D}, here by a factor of about $1/(1+2n/\nu)$ for $n$ slices without signal. With 29 slices and $\nu\simeq65$ to 150 in our bands of four multipoles the effect is large at low multipoles, where the response dominates, and small at high multipoles, so that power moves from the response to the white part and the model falls below the data. A simulation with the 971 band powers at $k<0.15\,h\,{\rm Mpc}^{-1}$ and the signal-to-noise ratio of the $z_0=0.5$ map recovers 0.64 of the response amplitude and $\chi^2=898$ with the covariance made from the simulated spectra, and an unbiased amplitude with $\chi^2=970$ with the one made from the true spectra. On the data, in the same bands, the same change raises the response amplitude of that map from 0.22 to 0.36 and removes the offset between model and data.

\paragraph{Jackknife.} We divide the DESI overlap into $K=32$ regions with equal numbers of map pixels in HEALPix nested order. With region $c$ omitted we remeasure the cross-spectra and their band windows and refit, with the covariance of the full footprint and starting from the full solution. For the parameter vector $\theta^{(-c)}$ of a map, with mean $\overline{\theta}$ over the deletions,
\begin{equation}
 \operatorname{Cov}(\theta)=\frac{K-1}{K}\sum_c
 (\theta^{(-c)}-\overline{\theta})(\theta^{(-c)}-\overline{\theta})^{\!T}.
\end{equation}
The maps share the regions, which gives the covariance between their kernels. For the realizations of the kernels in section~\ref{sec:s8method} we combine the curves and not the parameters, $R=R_{\rm full}+\sqrt{(K-1)/K}\,\sum_c\xi_c\,(R^{(-c)}-\overline{R})$ with unit normal $\xi_c$ common to all maps: the amplitudes of two nearly cancelling Gaussians vary by many times their value between the deletions, while their sum does not. The jackknife is conservative. For independent Gaussian fields on the DESI overlap with the same regions and bands it overestimates the variance of a band power by factors of 1.6, 1.4 and 1.25 for bands of 4, 10 and 20 multipoles, because pairs of points in different regions are removed twice~\cite{2109.07071}; the ratio of the jackknife variances of our band powers to those of the model covariance shows the same pattern. Errors of the parameters are therefore overestimated by 10 to 25\%, which is why the threshold for an added component is set at 1.8 jackknife errors.

\end{document}